 \documentclass[journal,a4paper, 10pt]{IEEEtran}
\usepackage[utf8]{inputenc}
\usepackage{amsmath,amssymb,amsfonts}
\usepackage{graphicx}
\usepackage{cite}
\usepackage{booktabs}
\usepackage{microtype}
\usepackage{bm}
\usepackage{xcolor}

\usepackage{standalone}
\usepackage{pgfplots}

\usepackage{pgfplots}
\usepackage{xcolor}
\usepackage{amsthm}
\newtheorem{lemma}{Lemma}
\usetikzlibrary{calc}

\definecolor{color_ec}{HTML}{a8c256}
\definecolor{color_iec}{HTML}{00509d}
\definecolor{color_tmrd}{HTML}{941b0c}
\definecolor{color_tmrd_cal}{HTML}{ffbe0b}
\definecolor{color_ts}{HTML}{333333}
\definecolor{color_mobilenet}{HTML}{d95f02}
\definecolor{color_resnet}{HTML}{7570b3}
\definecolor{color_convnext}{HTML}{1b9e77}
\definecolor{color_alexnet}{HTML}{e7298a}
\definecolor{color_ord}{HTML}{222222}
\definecolor{color_ord}{HTML}{222222}
\definecolor{color_sota1}{HTML}{769673}
\definecolor{color_sota2}{HTML}{9cde9f}
\definecolor{color_atc0}{HTML}{ffc300}
\definecolor{color_atc1}{HTML}{e36414}
\definecolor{color_atc2}{HTML}{9a031e}
\definecolor{delta_raw}{HTML}{c1121f}
\definecolor{delta_cal}{HTML}{f77f00}
\definecolor{color_resnet_quantized}{HTML}{4cc9f0} 
\definecolor{color_ba1k}{HTML}{4ecdc4}
\definecolor{color_ba2500}{HTML}{7f5539}
\definecolor{color_ba5k}{HTML}{f07167}
\definecolor{color_ba10k}{HTML}{88e217}
\definecolor{color_ba45k}{HTML}{034078}
\definecolor{color_iec2}{HTML}{f54952}

\pgfplotsset{
    style_ec/.style={
        no marks,
        draw=color_ec,
        line width=0.7pt
    },
    style_iec/.style={
        no marks,
        draw=color_iec,
        line width=0.7pt
    },
    style_tmrd/.style={
        no marks,
        draw=color_tmrd,
        line width=0.8pt
    },
style_tmrd_cal/.style={
    draw=color_tmrd_cal,
    line width=0.7pt,
    dashed,
},
    style_ts/.style={
        no marks,
        draw=color_ts,
        line width=0.7pt,
        dashed
    },
    style_mobilenet/.style={
        no marks,
        draw=color_mobilenet,
        line width=0.9pt
    },
    style_resnet/.style={
        no marks,
        draw=color_resnet,
        line width=0.9pt
    },
    style_convnext/.style={
        no marks,
        draw=color_convnext,
        line width=0.9pt
    },
    style_alexnet/.style={
        no marks,
        draw=color_alexnet,
        line width=0.9pt
    },
    style_ord/.style={
        no marks,
        draw=color_ord,
        line width=0.9pt,
        dotted
    },
delta raw/.style={
        delta_raw,
        solid,
        thick,
        no marks,
    },
    delta cal/.style={
        delta_cal,
        dashed,
        thick,
        no marks,
    },
    ba1k/.style={
        color_ba1k,
semithick,
        mark=none
    },
    ba2500/.style={
        color_ba2500, semithick, mark=none
    },
    ba5k/.style={
        color_ba5k, semithick, mark=none
    },
    ba10k/.style={
        color_ba10k, semithick, mark=none
    },
    ba45k/.style={
        color_ba45k, dashed, thick, mark=none
    }
}

\def\addlegendimage{\csname pgfplots@addlegendimage\endcsname}

\pgfplotsset{
    custom legend/.style={
        /pgfplots/legend image code/.code={
            \draw[##1] (0cm,0cm)--(0.35cm,0cm);
        }
    }
}

\newcommand{\E}{\mathbb{E}}
\newcommand{\I}{I}

\newcommand\emphasis[1]{\textcolor{black}{#1}}

\begin{document}

\title{Model-Aware Rate--Distortion Benchmarks and Operating-Point Information Requirements for Task-Oriented Source Coding}

\author{Andriy Enttsel, \IEEEmembership{Member, IEEE}, Vincent Corlay, \IEEEmembership{Member, IEEE}
\thanks{The authors are with Mitsubishi Electric R\&D Centre Europe, Rennes, France (e-mail: \{a.enttsel,v.corlay\}@fr.merce.mee.com).}
\thanks{This work has been submitted to the IEEE for
possible publication. Copyright may be transferred
without notice, after which this version may no
longer be accessible.}
}

\maketitle

\begin{abstract}
We derive model-aware rate--distortion benchmarks for task-oriented source coding and estimate hard- and soft-output limits for classification using finite-sample Blahut--Arimoto. We show that the information required from a task model depends on the operating point, and use the benchmarks to diagnose gaps in model splitting and multi-task coding.
\end{abstract}


\section{Introduction}

Task-oriented source coding (TOSC), also known as coding for
machines (CfM), communicates information for inference tasks
such as classification, detection, and
segmentation~\cite{Duan2020TIP,Yang_TPAMI2024,Harell2025TPAMI}.
Unlike conventional compression, which primarily targets
reconstruction or perceptual fidelity \cite{Hu_TPAMI2022}, TOSC aims to preserve
task performance while minimizing communication rate.

A prevalent TOSC architecture is model splitting~\cite{Harell2025TPAMI}: the transmitter computes and compresses intermediate features, while the receiver completes inference. Because the split point determines both the transmitted representation and the computation assigned to each endpoint, it couples communication rate, task fidelity, and computational load.

Different models and split points may retain different levels of task-relevant information, while practical codecs exploit this information with varying efficiency. To distinguish these effects, we build on indirect rate--distortion (iRD) theory to develop model-aware rate--distortion \textit{benchmarks} that characterize the ideal performance attainable from the outputs of a deployed task model, independently of the codec implementation.

\subsection{Scope and Contributions}

Our conference version~\cite{Enttsel2026ICIP} introduced
model-aware rate--distortion limits for single-task TOSC, including
hard-output estimate-and-compress benchmarks. This paper extends
that work by developing a unified framework for hard and soft model
outputs, making the soft-output limits computable for classification, and by characterizing the information required to preserve individual rate--distortion \textit{operating points}. We also broaden the comparisons with practical coding systems to demonstrate the framework's value
as a benchmark.

The contributions are as follows:
\begin{itemize}

\item We formulate model-aware rate--distortion limits for general
task variables and distortion measures and relate them to oracle and unrestricted iRD limits. For classification, we derive hard-output bounds and a finite-sample Blahut--Arimoto estimator for soft-output task-model rate--distortion (TMRD), exposing the performance difference between coding hard and soft model outputs.

\item We show that the task information a model must retain depends on
the operating point. Under Hamming loss, we
identify two regimes based on whether all reconstruction labels are
active, with different posterior information requirements. This
characterization supports \textit{model selection}, since at higher distortions
lower-complexity models may approach the performance of more capable
ones.

\item We use these benchmarks to assess practical model-splitting and multi-task feature-coding systems, identifying overheads associated with encoder constraints and broader task requirements. We also examine the effect of weight quantization on TMRD.

\end{itemize}
 
\subsection{Related Work}

iRD theory provides the information-theoretic foundation for TOSC.
It considers settings in which the encoder observes the latent task
variable only indirectly, while distortion is measured with respect
to that variable~\cite{Dobrushin1962TIT,Witsenhausen1980TIT}. 
The same framework has also been applied to characterize semantic communication, a paradigm closely related to TOSC~\cite{Liu2021ISIT, Liu2022TCOMM}.

Bajić~\cite{Bajic2025MIRP} derives \textit{oracle} rate--accuracy bounds and reports gaps of up to several orders of magnitude relative to practical CfM codecs. The information-bottleneck principle~\cite{Tishby1999AACCCC} is discussed
as a means of narrowing these gaps by removing task-irrelevant information.
By contrast, our iRD-based model-aware bounds provide an \textit{achievable} rate--distortion reference conditioned on the outputs of a deployed model, thereby accounting for the task information retained by 
that model.

Harell et al.~\cite{Harell2025TPAMI} analyze full-input coding, model splitting, and direct coding for machines using rate--distortion formulations in which distortion measures the change in task-model output caused by compression. 
Our work instead builds on iRD theory, which allows distortion to be defined with respect to the latent task variable even though it is not observed by the encoder. The resulting benchmark therefore captures the information loss already incurred by the deployed model.

When specialized to classification, our framework relates to Cao et
al.~\cite{Cao_Entropy2025}, who derive the rate--distortion-optimal
stochastic mapping from observations to reconstructed labels and use it
to guide compression. Their ``soft classifier'' is the optimized mapping
itself, whereas our soft output is the score vector of a deployed
classifier, for which we optimize coding.

Computational complexity is another fundamental aspect of practical TOSC systems, and it has been studied jointly with rate and task performance. The SC2 benchmark~\cite{matsubara2023TMLR}
compares split-computing systems by task performance, transmitted data
size, and encoder size. Duan et al.~\cite{Duan2024JIVP} show that
limiting encoder capacity can increase the rate required for a given
classification performance. Chai et al.~\cite{Chai_2026IoTJ} propose a
rate--distortion--complexity framework using mutual information as a
proxy for encoder complexity. Complementing these approaches, we use our model-aware rate--distortion benchmark to examine computational implications without assuming a particular model-splitting architecture or coding mechanism, and without imposing a single scalar measure of complexity.

\section{Model-Aware Rate--Distortion Bounds}
\label{sec:background}

This section first reviews rate--distortion limits underlying single-task TOSC (or CfM), and then develops model-aware limits that account for a deployed task model. Although iRD theory is well established in information theory and semantic communication, its connection to TOSC does not appear to have received explicit attention, where standard rate--distortion formulations are common (e.g.,~\cite{Harell2025TPAMI}).

\subsection{Indirect and oracle rate--distortion functions}

A TOSC system communicates an observation, such as an image or video, so that a remote receiver can recover task-relevant information, such as a class label or object identity. The objective is to minimize the communication rate while meeting a specified level of task fidelity.

Let $Y$ denote the task-relevant random variable, $X$ the observation available at the transmitter, and $\hat Y$ the task reconstruction produced at the receiver. Their relationship is described by the Markov chain
\begin{equation}
    Y \rightarrow X \rightarrow \hat Y .
    \label{eq:ird_markov}
\end{equation}
The conditional probability $p(x\mid y)$ describes how the observation is generated from the task variable, while the encoder and decoder together induce the reconstruction test channel $p(\hat y\mid x)$. Under this signal flow, the fundamental rate--distortion limit is the indirect rate--distortion function \cite{Dobrushin1962TIT,Witsenhausen1980TIT, Liu2021ISIT, Liu2022TCOMM}:
\begin{equation}
\tag{iRD}
R_X(D)=\inf_{p(\hat y\mid x)} \I(X;\hat Y)
\quad \mathrm{s.t.}\quad
\E[d(Y,\hat Y)]\leq D .
\label{eq:ird}
\end{equation}
Here, $d:\mathcal{Y}\times\widehat{\mathcal{Y}}\rightarrow[0,\infty)$ is the task distortion, chosen to reflect the application; examples include Hamming distortion for classification and squared error for regression. With logarithms to base two, $\I(X;\hat Y)$ is measured in bits per source sample and gives the asymptotic rate required to describe the task reconstruction\footnote{We note that, for a single task, the excess-risk formulation of predictive compression studied
by Dubois et al.~\cite{Dubois_Neurips2021}, can be recast as \eqref{eq:ird}, up to a shift of the distortion threshold by the Bayes risk based on $X$. Moreover, under log loss, \eqref{eq:ird} reduces to the information bottleneck~\cite{Tishby1999AACCCC,Yu_ICC2025}.}. 

The distortion constraint in \eqref{eq:ird} depends on $Y$,
which is not observed by the encoder. Thus, for a given observation $x$, the encoder cannot directly evaluate the task loss $d(Y,\hat y)$. The standard indirect rate--distortion reduction addresses this difficulty by replacing the unobserved loss with its conditional expectation given $X$
~\cite{Dobrushin1962TIT,Witsenhausen1980TIT}:
\begin{equation}
\bar d(x,\hat y)
=\E[d(Y,\hat y)\mid X=x].
\label{eq:general-effective-distortion}
\end{equation}
Because $\hat Y$ is generated from $X$, the Markov chain \eqref{eq:ird_markov}  ensures that
conditioning on $\hat Y$ does not change the distribution
of $Y$ given $X$. Averaging the effective distortion
over the encoder channel therefore preserves the
expected task loss:
\begin{equation}
\E[d(Y,\hat Y)]
=\E[\bar d(X,\hat Y)].
\label{eq:general-effective-identity}
\end{equation}
The iRD problem can thus be expressed as an ordinary
rate--distortion problem on $X$ with distortion $\bar d$:
\begin{equation}
R_X(D)=\inf_{p(\hat y\mid x)} \I(X;\hat Y)
\quad\text{s.t.}\quad
\E[\bar d(X,\hat Y)]\leq D.
\label{eq:ird-effective}
\end{equation}
Therefore, replacing $d$ with effective distortion $\bar d$ only changes how the distortion is expressed, but not the rate–distortion problem or its expected task loss. The same reduction applies when the encoder is restricted to an intermediate representation $Z=g(X)$: the effective distortion \eqref{eq:general-effective-distortion} is then conditioned on $Z$ rather than $X$ \cite{Dobrushin1962TIT,Witsenhausen1980TIT,Yu_ICC2025}.

Evaluating iRD nevertheless remains challenging for high-dimensional observations such as images. Tractable analytical solutions are largely limited to structured source models \cite{Liu2021ISIT,Liu2022TCOMM}, while data-driven neural approaches have also begun to address its estimation \cite{Yu_ICC2025}. 
A useful reference is therefore the ordinary direct rate--distortion function of the task variable:
\begin{equation}
\tag{oRD}
R_Y(D)=\inf_{p(\hat y\mid y)} \I(Y;\hat Y)
\quad \mathrm{s.t.}\quad
\E[d(Y,\hat Y)]\leq D .
\label{eq:ord}
\end{equation}
This oracle function describes the rate--distortion trade-off when the encoder has direct access to $Y$. Since the encoder observes $X$, the data-processing inequality gives $R_Y(D)\leq R_X(D)$.

Thus, $R_Y(D)$ is a lower reference for TOSC, which need not be achievable when the encoder observes only $X$. If $Y$ is determined by $X$, then $R_Y(D)=R_X(D)$, and the oracle bound is achievable. For discrete $Y$, this condition is equivalent to $H(Y\mid X)=0$. Otherwise, the observation retains uncertainty about the task variable, making some distortion
levels on the oracle curve unattainable by any encoder.

For classification with Hamming distortion and a uniform class prior, \eqref{eq:ord} admits a closed-form expression~\cite{Cover_2006,Bajic2025MIRP}, making it a convenient analytical benchmark. 
For MNIST classification, previous studies report that the iRD curve essentially coincides with this oracle curve \cite{Bajic2025MIRP,Yu_ICC2025,Enttsel2026ICIP}.

The iRD function in \eqref{eq:ird} allows any channel from $X$ to $\hat Y$, while \eqref{eq:ord} assumes direct access to $Y$. Neither curve, by itself, identifies the performance loss caused by restricting the system to a particular deployed task model. Our conference version introduced model-aware rate--distortion bounds to make that restriction explicit and to account for task-model suboptimality \cite{Enttsel2026ICIP}.
The following subsection reviews these model-conditioned limits and extends the formulation to soft model outputs.

\subsection{Task-model-aware limits}

Let a deployed task model produce a \textit{hard} output $\tilde Y=f(X)$, i.e., a task estimate taking values in the task alphabet. The distortion inherent to this hard output is
\begin{equation}
D_{\rm HTM}=\E[d(Y,\tilde Y)].
\end{equation}
More generally, let $Z=h(X)$ denote a representation produced by the model. Restricting the encoder to depend on $X$ only through $Z$ gives
\begin{equation}
R_Z(D)
=\inf_{p(\hat y\mid z)}\I(Z;\hat Y)
\quad \mathrm{s.t.}\quad
\E[d(Y,\hat Y)]\leq D.
\label{eq:representation}
\end{equation}
This is the ideal rate--distortion limit for the fixed representation $Z$: it accounts for the information about $Y$ retained in $Z$, while abstracting away the inefficiency of practical compression.

A conventional estimate-and-compress (E\&C) architecture first forms the estimate $\tilde Y$ and then compresses it to $\hat Y$. Its compressor is optimized to reproduce the model output:
\begin{equation}
\tag{E\&C}
R_{\tilde Y}^{\rm E\&C}(D_{\tilde Y})
=\inf_{p(\hat y\mid\tilde y)} \I(\tilde Y;\hat Y)
\quad \mathrm{s.t.}\quad
\E[d(\tilde Y,\hat Y)]\leq D_{\tilde Y}.
\label{eq:ec}
\end{equation}
The constraint in \eqref{eq:ec} measures distortion relative to $\tilde Y$, whereas system performance is measured relative to $Y$. These distortions generally differ, so the task distortion $D$ of an E\&C test channel must be evaluated under the joint law of
$(Y,\tilde Y,\hat Y)$.

Optimizing compression directly for task distortion instead gives the indirect estimate-and-compress (iE\&C) benchmark, obtained by setting $Z=\tilde Y$ in \eqref{eq:representation}:
\begin{equation}
\tag{iE\&C}
R_{\tilde Y}(D)
=\inf_{p(\hat y\mid\tilde y)} \I(\tilde Y;\hat Y)
\quad \mathrm{s.t.}\quad
\E[d(Y,\hat Y)]\leq D.
\label{eq:iec}
\end{equation}
This is the best rate--distortion performance available to an encoder restricted to $\tilde Y$. It includes the channels used by conventional
E\&C, while choosing the channel to minimize distortion with respect to $Y$. Thus, at a given task distortion, iE\&C is no worse than any
E\&C channel attaining that distortion. It remains a representation-conditioned limit and can lie above the unrestricted iRD function.

The hard estimate need not be the only output of the deployed model.
Let $V=g(X)$ denote a \textit{soft} output that retains graded
information about the possible task outputs, with $\tilde Y=\phi(V)$
denoting the corresponding hard output. Specializing \eqref{eq:representation} to $Z=V$ gives the task-model rate--distortion function (TMRD):
\begin{equation}
\tag{TMRD}
R_V(D)
=\inf_{p(\hat y\mid v)}\I(V;\hat Y)
\quad \mathrm{s.t.}\quad
\E[d(Y,\hat Y)]\leq D.
\label{eq:tmrd}
\end{equation}
TMRD characterizes the ideal rate--distortion performance attainable
from the model output $V$.

For discrete $\tilde Y$ with finite entropy, a simple operational
baseline is obtained by time-sharing~\cite[Ch.~8]{Yeung_2008}
between two modes. In the first, the task model is not evaluated
and the receiver outputs a fixed reconstruction $\hat y_0^\star$
minimizing the expected distortion, with
$D_0=\E[d(Y,\hat y_0^\star)]$. In the second, the task model is
evaluated and its hard output $\tilde Y$ is transmitted losslessly,
requiring asymptotic rate $H(\tilde Y)$ and yielding distortion
$D_{\rm HTM}$. When $D_{\rm HTM}<D_0$, a fixed schedule selecting
the second mode for a fraction $\alpha$ of source symbols achieves
\begin{equation}
R_{\rm TS}(\alpha)=\alpha H(\tilde Y),
\quad
D_{\rm TS}(\alpha)=\alpha D_{\rm HTM}+(1-\alpha)D_0.
\label{eq:ts_param}
\end{equation}
Eliminating $\alpha$ gives
\begin{equation}
R_{\rm TS}(D)
=\frac{D_0-D}{D_0-D_{\rm HTM}}H(\tilde Y),
\qquad D_{\rm HTM}\leq D\leq D_0,
\label{eq:ts_rate}
\end{equation}
so $R_{\tilde Y}(D)\leq R_{\rm TS}(D)$ on this interval. If $D_{\rm HTM}\geq D_0$, this construction gives no nontrivial upper bound.

When $V$ is a deterministic function of $X$ and $\tilde Y$ is a deterministic function of $V$, the data-processing inequality gives the following chain:
\begin{equation}
R_Y(D)
\leq R_X(D)
\leq R_V(D)
\leq R_{\tilde Y}(D)
\leq R_{\rm TS}(D)
\label{eq:ordering}
\end{equation}
Here, $R_Y(D)$ is the oracle function and $R_X(D)$ is the unrestricted iRD function. The terms $R_X(D)$, $R_V(D)$, and $R_{\tilde Y}(D)$ correspond to progressively more restrictive encoder representations. 
The rightmost inequality is valid over the distortion range specified in \eqref{eq:ts_rate}.

\section{Specialization to Classification}
\label{sec:classification-computation}

We now specialize the model-aware limits to classification.
Let $\mathcal{Y}=\{1,\ldots,K\}$ denote the class alphabet,
with prior $\pi_j=p(Y=j)$, and consider Hamming distortion
$d(y,\hat y)=\mathbf{1}\{y\neq\hat y\}$.
The resulting end-to-end task distortion is
\begin{equation}
D=p(\hat Y\neq Y)
=1-\sum_{j=1}^{K}\pi_j
p(\hat Y=j\mid Y=j).
\label{eq:task-dist}
\end{equation}
We first recall the Blahut--Arimoto (BA) algorithm
~\cite{Blahut1972TIT,Cover_2006}, then apply it to
compute the oracle and model-aware bounds.

\subsection{Blahut--Arimoto Algorithm}

For a finite-alphabet source $U\sim p(u)$ and
distortion measure $d(u,\hat y)$, the
BA algorithm minimizes
$I(U;\hat Y)+\lambda\E[d(U,\hat Y)]$.
For each $\lambda\geq0$, it alternates between
updates of the reconstruction test channel and its
marginal:
\begin{align}
q_\lambda(\hat y\mid u)
&=
\frac{q_\lambda(\hat y)\,2^{-\lambda d(u,\hat y)}}
{\sum_{\hat y'}q_\lambda(\hat y')\,2^{-\lambda d(u,\hat y')}},
\label{eq:class-ba-channel-general}\\
q_\lambda(\hat y)
&=\sum_u p(u)q_\lambda(\hat y\mid u).
\label{eq:class-ba-marginal-general}
\end{align}
After convergence, the rate and expected distortion are
\begin{align}
R(\lambda)
&=\sum_{u,\hat y}p(u)q_\lambda(\hat y\mid u)
\log_2\frac{q_\lambda(\hat y\mid u)}{q_\lambda(\hat y)},\\
D(\lambda)
&=\sum_{u,\hat y}p(u)q_\lambda(\hat y\mid u)d(u,\hat y).
\end{align}
Sweeping $\lambda$ traces the rate--distortion
curve. In the following computations, the source
distribution and distortion measure are chosen
according to the bound being evaluated.

Note that BA not only estimates the rate--distortion curve but also determines
the test channel~\eqref{eq:class-ba-channel-general} for each operating point.
For i.i.d. sources, these operating points are asymptotically achievable by standard
lossy source coding. For example, with shared randomness, channel simulation can realize the BA test channel at rates approaching $I(U;\hat Y)$~\cite{LiFTCIT2024}.

\subsection{Oracle rate--distortion function for classification}

Under Hamming distortion, \eqref{eq:ord} is the direct rate--distortion function of the categorical source $Y$ with prior $\{\pi_j\}_{j=1}^{K}$. Its zero-rate distortion is
\begin{equation}
D_0=1-\max_j\pi_j.
\label{eq:class-D0}
\end{equation}
For a uniform class prior, $\pi_j=1/K$, $D_0 = 1 - 1 / K$ and  the function has the closed form~\cite{Cover_2006,Bajic2025MIRP} 
\begin{equation}
R_Y(D)=
\begin{cases}
\log_2 K-h_2(D)-D\log_2(K-1),\\
&\hspace{-4em} 0\leq D\leq D_0,\\
0, & \hspace{-4em} D>D_0,
\end{cases}
\label{eq:uniform}
\end{equation}
where
$h_2(D)=-D\log_2D-(1-D)\log_2(1-D)$ is the binary entropy function. For a nonuniform class prior, \eqref{eq:ord} can be computed numerically using the BA algorithm. 
In either case, the resulting curve serves as an oracle benchmark because it assumes that the encoder observes the true class label $Y$.

\subsection{Softmax classifier}

Let a fixed classification model produce logits $\ell(X)\in\mathbb{R}^K$. Define its soft output and hard estimate as
\begin{align}
V &= g(X)=\operatorname{softmax}(\ell(X))\in\Delta^{K-1},
\label{eq:class-soft-output}\\
\tilde Y &= \arg\max_k V_k,
\label{eq:class-hard-output}
\end{align}
where $\Delta^{K-1}$ denotes the probability simplex. In general, the model scores $V_k$ need not equal the true posterior probabilities $p(Y=k\mid X)$.

The hard classifier is characterized by the confusion matrix
$\mathbf C=[C_{kj}]_{k,j=1}^K$, where
\begin{equation}
C_{kj}=p(\tilde Y=k\mid Y=j),
\qquad
p(\tilde Y=k)=\sum_{j=1}^{K}\pi_j C_{kj}.
\label{eq:confusion}
\end{equation}
In practice, $\mathbf C$ and the class prior are estimated from labeled data.
The hard-output distortion\footnote{The corresponding top-1 accuracy is
$1-D_{\mathrm{HTM}}$.} and the posterior distribution of the true class given the hard estimate are
\begin{align}
&D_{\mathrm{HTM}}
=\E[\mathbf{1}\{Y\neq\tilde Y\}]
=\sum_{j=1}^{K}\pi_j(1-C_{j j}),
\label{eq:class-model-distortion}\\
&p(Y=j\mid\tilde Y=k)
=\frac{\pi_j C_{k j}}
{\sum_{\ell=1}^{K}\pi_\ell C_{k\ell}}.
\label{eq:class-posterior}
\end{align}
The posterior expression follows from Bayes' rule and \eqref{eq:confusion}, provided that $p(\tilde Y=k)>0$.

\subsection{Hard-output benchmarks}

In conventional E\&C, the compressor is optimized to reproduce $\tilde Y$. We apply BA using the source distribution $p(\tilde y)$ and Hamming distortion $d(\tilde y,\hat y)=\mathbf{1}\{\tilde y\neq\hat y\}$. The resulting test channel $q_\lambda^{\mathrm{E\&C}}(\hat y\mid\tilde y)$ is optimal for reproducing the classifier output. To evaluate its distortion with respect to the true class $Y$, we compose this channel with the classifier's confusion probabilities to obtain the channel
\begin{equation}
p(\hat Y=\hat y\mid Y=j)
=\sum_{k=1}^{K}
q_\lambda^{\mathrm{E\&C}}(\hat y\mid k)C_{k j},
\label{eq:ec-overall-channel}
\end{equation}
Substituting it into \eqref{eq:task-dist}
gives the resulting E\&C task distortion:
\begin{equation}
D(\lambda)
=1-\sum_{j=1}^{K}\pi_j\sum_{k=1}^{K}
q_\lambda^{\mathrm{E\&C}}(j\mid k)C_{k j}.
\label{eq:ec-task-distortion}
\end{equation}
which accounts for both classifier errors and errors introduced by compression.

\newcommand{\panelmark}[2][0.9,0.9]{%
    \node[
        anchor=north east,
        font=\scriptsize,
        inner sep=1pt
    ] at (rel axis cs:#1) {#2};
}

\begin{figure*}[t]
\centering
\begin{tikzpicture}

\pgfplotsset{
    every axis/.append style={
        font=\scriptsize,
        width=1.02in,
        height=1.05in,
    	xmax=1.0,
        ymin=0,
        grid=major,
        grid style={black!10},
        xlabel near ticks,
        ylabel near ticks,
        unbounded coords=discard,
        scale only axis,
        xlabel={$D$},
        title style={font=\scriptsize, yshift=-5pt},
    }
}

\begin{axis}[
    name=mnist axis,
    ylabel={$R$ [bits/sample]},
    ymax=3.3
]

\addplot[style_ts]
table[x=distortion,y=rate,col sep=comma]{data/mnist/timesharing.csv};

\addplot[style_ec]
table[x=distortion,y=rate,col sep=comma]{data/mnist/ec.csv};

\addplot[style_iec]
table[x=distortion,y=rate,col sep=comma]{data/mnist/iec.csv};

\addplot[style_tmrd]
table[x=distortion,y=rate,col sep=comma]{data/mnist/tmrd.csv};

\addplot[style_ord]
table[x=dist, y=rate]{data/mnist/ord.csv};
\panelmark{MNIST}
\end{axis}

\begin{axis}[
    name=cifar axis,
    at={(mnist axis.north east)},
    anchor=north west,
    ymax=6.7,
xmin=0.2,
    xshift=12pt,
]

 \addplot[style_ord] 
table[x=dist, y=rate]{data/cifar100/ord.csv};
\addplot[style_ts]
table[x=distortion,y=rate,col sep=comma]{data/cifar100/timesharing.csv};
\addplot[style_ec]
table[x=distortion,y=rate,col sep=comma]{data/cifar100/ec.csv};
\addplot[style_iec]
table[x=distortion,y=rate,col sep=comma]{data/cifar100/iec.csv};
\addplot[style_tmrd]
table[x=distortion,y=rate,col sep=comma]{data/cifar100/tmrd.csv};
\panelmark{CIFAR-100}
\end{axis}

\begin{axis}[
    name=mobilenet axis,
    at={(cifar axis.north east)},
    anchor=north west,
    ymax=10,
    xmin=0.15,
    xshift=15pt,
    ytick={0,2,4,6,8,10},
    legend to name=boundlegend,
    legend columns=6,
    legend cell align=left,
    legend style={
        draw=none,
        fill=none,
        inner xsep=0,
        inner ysep=0,
        column sep=5pt,
        font=\scriptsize,
        legend image post style={xscale=0.7}
    }
]
\addplot[style_ord]
table[x=distortion,y=rate,col sep=comma]{data/ord.csv};
\addlegendentry{oRD}

\addplot[style_ts]
table[x=distortion,y=rate,col sep=comma]{data/mobilenet_large/timesharing.csv};
\addlegendentry{TS}

\addplot[style_ec]
table[x=distortion,y=rate,col sep=comma]{data/mobilenet_large/ec.csv};
\addlegendentry{E\&C}

\addplot[style_iec]
table[x=distortion,y=rate,col sep=comma]{data/mobilenet_large/iec.csv};
\addlegendentry{iE\&C}

\addplot[style_tmrd]
table[x=distortion,y=rate,col sep=comma]{data/mobilenet_large/tmrd.csv};
\addlegendentry{TMRD}

\addplot[style_tmrd_cal]
table[x=distortion,y=rate,col sep=comma]{data/mobilenet_large/tmrd_calibrated.csv};
\addlegendentry{calibrated TMRD}

\panelmark{MobileNet}
\end{axis}

\begin{axis}[
    name=resnet axis,
    at={(mobilenet axis.north east)},
    anchor=north west,
    xshift=5pt,
xmin=0.15,
ymax=10,
ytick={0,2,4,6,8,10},
    yticklabels={}
]
\addplot[style_ord]
table[x=distortion,y=rate,col sep=comma]{data/ord.csv};
\addplot[style_ts]
table[x=distortion,y=rate,col sep=comma]{data/resnet50/timesharing.csv};
\addplot[style_ec]
table[x=distortion,y=rate,col sep=comma]{data/resnet50/ec.csv};
\addplot[style_iec]
table[x=distortion,y=rate,col sep=comma]{data/resnet50/iec.csv};
\addplot[style_tmrd]
table[x=distortion,y=rate,col sep=comma]{data/resnet50/tmrd.csv};
\addplot[style_tmrd_cal]
table[x=distortion,y=rate,col sep=comma]{data/resnet50/tmrd_calibrated.csv};
\panelmark{ResNet-50}
\end{axis}

\begin{axis}[
    name=convnext axis,
    at={(resnet axis.north east)},
    anchor=north west,
    xshift=5pt,
ymax=10,
xmin=0.15,
ymin=0,
ytick={0,2,4,6,8,10},
    yticklabels={}
]
\addplot[style_ord]
table[x=distortion,y=rate,col sep=comma]{data/ord.csv};
\addplot[style_ts]
table[x=distortion,y=rate,col sep=comma]{data/convnext_tiny/timesharing.csv};
\addplot[style_ec]
table[x=distortion,y=rate,col sep=comma]{data/convnext_tiny/ec.csv};
\addplot[style_iec]
table[x=distortion,y=rate,col sep=comma]{data/convnext_tiny/iec.csv};
\addplot[style_tmrd]
table[x=distortion,y=rate,col sep=comma]{data/convnext_tiny/tmrd.csv};
\addplot[style_tmrd_cal]
table[x=distortion,y=rate,col sep=comma]{data/convnext_tiny/tmrd_calibrated.csv};

\panelmark{ConvNeXt-Tiny}
\end{axis}

\begin{axis}[
    name=alexnet axis,
    at={(convnext axis.north east)},
    anchor=north west,
    xshift=5pt,
ymax=10,
xmin=0.35,
    yticklabels={},
ytick={0,2,4,6,8,10},
yticklabels={},
]
\addplot[style_ord]
table[x=distortion,y=rate,col sep=comma]{data/ord.csv};
\addplot[style_ts]
table[x=distortion,y=rate,col sep=comma]{data/alexnet/timesharing.csv};
\addplot[style_ec]
table[x=distortion,y=rate,col sep=comma]{data/alexnet/ec.csv};
\addplot[style_iec]
table[x=distortion,y=rate,col sep=comma]{data/alexnet/iec.csv};
\addplot[style_tmrd]
table[x=distortion,y=rate,col sep=comma]{data/alexnet/tmrd.csv};
\addplot[style_tmrd_cal]
table[x=distortion,y=rate,col sep=comma]{data/alexnet/tmrd_calibrated.csv};
\panelmark{AlexNet}
\end{axis}

\node[anchor=north]
at ($(mnist axis.south west)!0.5!(alexnet axis.south east)+(0,-0.65cm)$)
{\pgfplotslegendfromname{boundlegend}};

\end{tikzpicture}

\caption{Model-aware rate--distortion bounds for MNIST, CIFAR-100,
and four ImageNet classifiers.}
\label{fig:model_aware_bounds}
\end{figure*}
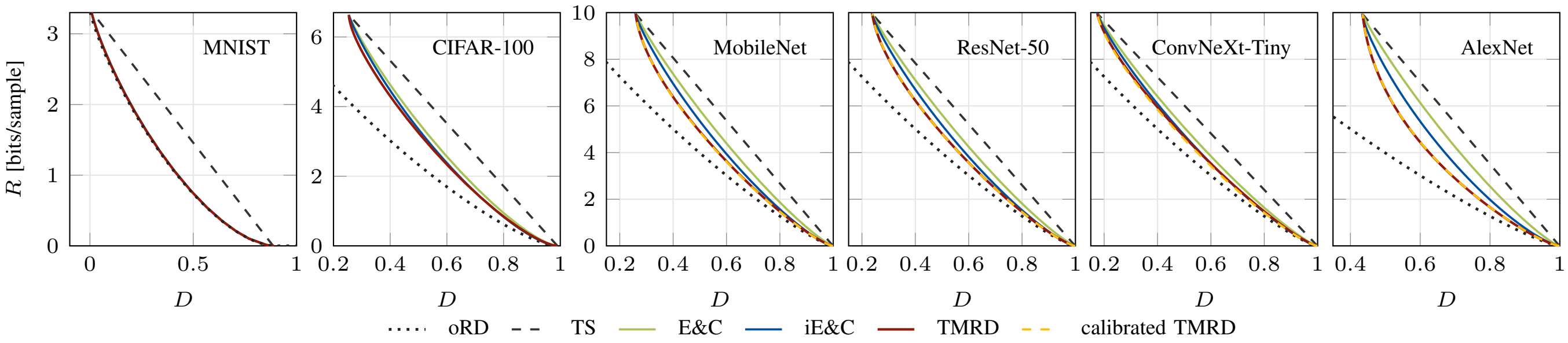

For iE\&C, the encoder representation is the hard estimate $Z=\tilde Y$. Following the general reduction in \eqref{eq:general-effective-distortion}, the distortion associated with compressor input $\tilde Y=k$ and reconstruction $\hat y$ is the expected task loss over the possible true classes:
\begin{align}
&\bar d_{\tilde Y}(k,\hat y)
=\E[\mathbf{1}\{Y\neq\hat y\}\mid\tilde Y=k]\\
&=\sum_{j=1}^{K}\mathbf{1}\{j\neq\hat y\}
  p(Y=j\mid\tilde Y=k)\\
&=1-p(Y=\hat y\mid\tilde Y=k)=1-\frac{C_{k\hat y}\pi_{\hat y}}
{\sum_{j=1}^{K}C_{k j}\pi_j}.
\label{eq:iec-effective}
\end{align}

The effective distortion is thus the probability
of an incorrect reconstruction conditioned on
the classifier's hard output. 

Applying BA with source distribution $p(\tilde y)$
and distortion $\bar d_{\tilde Y}$ gives the
iE\&C curve $R_{\tilde Y}(D)$. This is the lowest
rate attainable at each task distortion when
the encoder observes only the hard estimate.

The general time-sharing construction in \eqref{eq:ts_rate} specializes to classification with $D_0$ from \eqref{eq:class-D0}, $D_{\mathrm{HTM}}$ from \eqref{eq:class-model-distortion}, and lossless hard-output rate $H(\tilde Y)$. It provides an upper bound on $R_{\tilde Y}(D)$ for $D_{\mathrm{HTM}}\leq D\leq D_0$, without running BA.

\subsection{Soft-output TMRD}

The soft output $V$, defined in \eqref{eq:class-soft-output}, may retain task-relevant information discarded by the hard decision $\tilde Y$. Let $v$ denote a realization of $V$. Applying \eqref{eq:general-effective-distortion} with the representation $V$ gives
\begin{align}
\bar d_V(v,\hat y)
=\E[\mathbf{1}\{Y\neq\hat y\}\mid V=v]=1-p(Y=\hat y\mid V=v).
\label{eq:class-soft-effective}
\end{align}
Thus, the exact TMRD depends on the conditional distribution $p(Y\mid V=v)$, which need not coincide with the score vector $v$ produced by the classifier.
 Under Hamming distortion, the minimum
task distortion attainable with lossless access to $V$ is achieved
by the maximum a posteriori (MAP) decision. Since the
classifier's hard output $\tilde Y$ is also a function
of $V$, it cannot achieve a lower distortion. Therefore,
\begin{equation}
D_{\min,V}
=1-\E\!\left[\max_k p(Y=k\mid V)\right]
\leq D_{\rm HTM}.
\label{eq:min-soft-distortion}
\end{equation}
Two related cases are important. First, if $V$ is calibrated, in the sense that $p(Y=k\mid V=v)=v_k$, then the score vector gives the exact effective distortion, $\bar d_V(v,\hat y)=1-v_{\hat y}$. 
Moreover, under Hamming distortion and calibration, the Bayes-optimal decision is $\arg\max_k p(Y=k\mid V=v)=\arg\max_k v_k$. Thus, since $\tilde Y=\arg\max_k V_k$, the hard output is Bayes-optimal given $V$, and $D_{\min,V}=D_{\rm HTM}$.
Second, if $V=p(Y\mid X)$, then $V$ is the true posterior and is sufficient for $Y$ relative to $X$. Consequently, $p(Y\mid V=v)=v$ almost surely, and
\begin{equation}
\bar d_V(v,\hat y)=1-v_{\hat y},
\qquad
R_V(D)=R_X(D).
\label{eq}
\end{equation}
Thus, in this latter, stronger case, TMRD coincides with iRD, and again $D_{\min,V}=D_{\rm HTM}$.

Since $\tilde Y$ is a deterministic function of $V$, the model-aware curves satisfy \eqref{eq:ordering}. The gap between the soft- and hard-output curves quantifies the rate--distortion cost of discarding score information when replacing $V$ with $\tilde Y$. Soft classification and its relation to indirect rate--distortion have also been studied for multiclass composite sources~\cite{Cao_Entropy2025}; here, however, $V$ is the score vector produced by a fixed deployed classifier.

\subsection{Finite-sample computation of TMRD}

Computing the TMRD using BA requires the distribution of $V$
and the conditional probabilities $p(Y\mid V=v)$ appearing
in \eqref{eq:class-soft-effective}, both of which are generally unknown.

Given a labeled dataset
$\mathcal D=\{(x^{(i)},y^{(i)})\}_{i=1}^{N}$
and the corresponding model outputs
$v_i=g(x^{(i)})$, we approximate the distribution
of $V$ by an empirical distribution supported
on the observed outputs, following the plug-in
approach of~\cite{Harrison_TIT2008}:
\begin{equation}
\hat p_V(v)=\sum_{i=1}^{N}w_i\,\delta_{v_i}(v),
\qquad
w_i\geq0,\quad \sum_{i=1}^{N}w_i=1,
\label{eq:empirical-v}
\end{equation}
where $w_i=1/N$ for an unweighted sample.

The conditional probabilities are harder to estimate
directly, since observed score vectors rarely repeat.
We therefore use the classifier scores as plug-in estimates, $p(Y=k\mid V=v_i)\approx(v_i)_k$, yielding
the effective distortion
\begin{equation}
\hat d_i(\hat y)=1-(v_i)_{\hat y}.
\label{eq:plugin-class-distortion}
\end{equation}
This approximation is exact when the scores are calibrated,
as defined above; otherwise, it provides a surrogate
for the exact effective distortion.

For each $\lambda\geq0$, we specialize the general BA channel and marginal updates in~\eqref{eq:class-ba-channel-general} and~\eqref{eq:class-ba-marginal-general} to the empirical source:
\begin{equation}
q_\lambda(\hat y\mid i)=\frac{q_\lambda(\hat y)\,
2^{-\lambda\hat d_i(\hat y)}}
{\sum_{k=1}^{K}q_\lambda(k)\,
2^{-\lambda\hat d_i(k)}}, \quad
q_\lambda(\hat y)
=\sum_{i=1}^{N}w_iq_\lambda(\hat y\mid i),
\end{equation}
and iterate them until convergence. Sweeping $\lambda$ gives the empirical rate and plug-in distortion:
\begin{align}
\hat R_V(\lambda)
&=\sum_{i=1}^{N}w_i\sum_{\hat y=1}^{K}
q_\lambda(\hat y\mid i)
\log_2\frac{q_\lambda(\hat y\mid i)}{q_\lambda(\hat y)},
\label{eq:class-ba-rate}\\
\hat D^{\rm plug}(\lambda)
&=\sum_{i=1}^{N}w_i\sum_{\hat y=1}^{K}
q_\lambda(\hat y\mid i)\hat d_i(\hat y).
\label{eq:class-ba-distortion}
\end{align}

Because BA optimizes the plug-in distortion, 
we evaluate
the resulting channel against the observed labels to obtain the empirical task distortion. The empirical class prior
and class-conditional reconstruction probabilities are
\begin{align}
\hat\pi_j
&=\sum_{i=1}^{N}w_i\mathbf{1}\{y_i=j\},\\
\hat p_\lambda(\hat Y=k\mid Y=j)
&=\frac{1}{\hat\pi_j}\sum_{i=1}^{N}
w_i\mathbf{1}\{y_i=j\}q_\lambda(k\mid i),
\end{align}
for $\hat\pi_j>0$. Substituting these quantities into \eqref{eq:task-dist} yields
\begin{equation}
\hat D(\lambda)
=\sum_{i=1}^{N}w_i
\left[1-q_\lambda(y_i\mid i)\right].
\label{eq:class-observed-distortion}
\end{equation}
The difference between $\hat D^{\rm plug}$ and $\hat D$ reflects score miscalibration and finite-sample effects. Importantly, optimizing a surrogate distortion does not undermine the benchmark: when evaluated under the true task distortion, the resulting channel defines an achievable rate--distortion operating point and hence a conservative upper bound on TMRD.

\section{Information at a Single Operating Point}
\label{sec:point-specific-information}

The preceding section shows that the posterior $p(Y\mid V)$ determines
the entire TMRD curve. In deployment, however, the system typically
targets a single task distortion $D_\star$. Reaching this single operating point
may require less task information than preserving the whole curve,
creating the possibility of lower encoder complexity: a smaller model
may compute a representation $U$ directly from the input, or a
lightweight head may compute $U$ from split features.

Let $R_\star=R_V(D_\star)$ denote the TMRD rate at the selected
distortion. We ask what information is required from the lower-complexity representation to meet the reference $R_U(D_\star)\leq R_\star$.

To compare $U$ and $V$, including when they are produced by different
models, let $W=(U,V)$ denote their joint representation. We assume that
access to both representations does not improve the reference point:
\begin{equation}
    R_W(D_\star)=R_V(D_\star)=R_\star .
    \label{eq:joint-point-condition}
\end{equation}
Since $W$ contains $U$, $R_W(D_\star)\leq R_U(D_\star)$. Hence, any candidate meeting $R_U(D_\star)\leq R_\star$ must satisfy $R_U(D_\star)=R_\star$, and its optimal channel
is also optimal for $W$.

\begin{lemma}[Matching one operating point]
\label{lemma: match point}
Assume \eqref{eq:joint-point-condition} and Hamming distortion. Define
$\eta_k(w)=\Pr(Y=k\mid W=w)$, and let $\lambda>0$ be a finite multiplier
such that $D_\star$ minimizes $R_W(D)+\lambda D$. Let $r_U$ and $r_V$
denote the reconstruction marginals of the candidate and reference
channels, respectively.

A candidate channel $q_U(k\mid U)$ with distortion $D_\star$ attains
rate $R_\star$ if and only if
\begin{equation}
    q_U(k\mid U)
    =
    \frac{r_U(k)2^{\lambda\eta_k(W)}}{\mathcal Z_\star(W)}
    \quad\text{a.s. for every }k,
    \label{eq:point-equivalence}
\end{equation}
where the common normalizing factor is
\begin{equation}
    \mathcal Z_\star(w)
    =
    \sum_j r_V(j)2^{\lambda\eta_j(w)}
    =
    \sum_j r_U(j)2^{\lambda\eta_j(w)} .
    \label{eq:common-normalizer}
\end{equation}
\end{lemma}

\begin{proof}
If the candidate matches the reference point, both channels are optimal
for the same $W$-based problem. Applying the optimal channel form in
\eqref{eq:class-ba-channel-general} with $\bar d_W(w,k)=1-\eta_k(w)$, together with Csisz\'ar's uniqueness
result~\cite[Thm.~2]{Csiszar_1974TIT}, gives
\eqref{eq:point-equivalence} and \eqref{eq:common-normalizer}.
Conversely, since the candidate uses only $U$, we have
$I(W;\hat Y)=I(U;\hat Y)=\mathbb{E}[\log_2(q_U(\hat Y\mid U)/r_U(\hat Y))]$.
Substituting \eqref{eq:point-equivalence} into this log ratio cancels
$r_U(\hat Y)$ and leaves $\lambda\eta_{\hat Y}(W)-\log_2 \mathcal Z_\star(W)$.
Under Hamming distortion, $\mathbb{E}[\eta_{\hat Y}(W)]=\Pr(Y=\hat Y)=1-D$. Taking expectations gives
\begin{equation}
    I(W;\hat Y)+\lambda D
    =\lambda-\mathbb{E}[\log_2 \mathcal Z_\star(W)].
\end{equation}
The reference channel attains the same value. Since both channels have
distortion $D_\star$, their rates are equal, and the candidate rate is
$I(U;\hat Y)=R_\star$.
\end{proof}

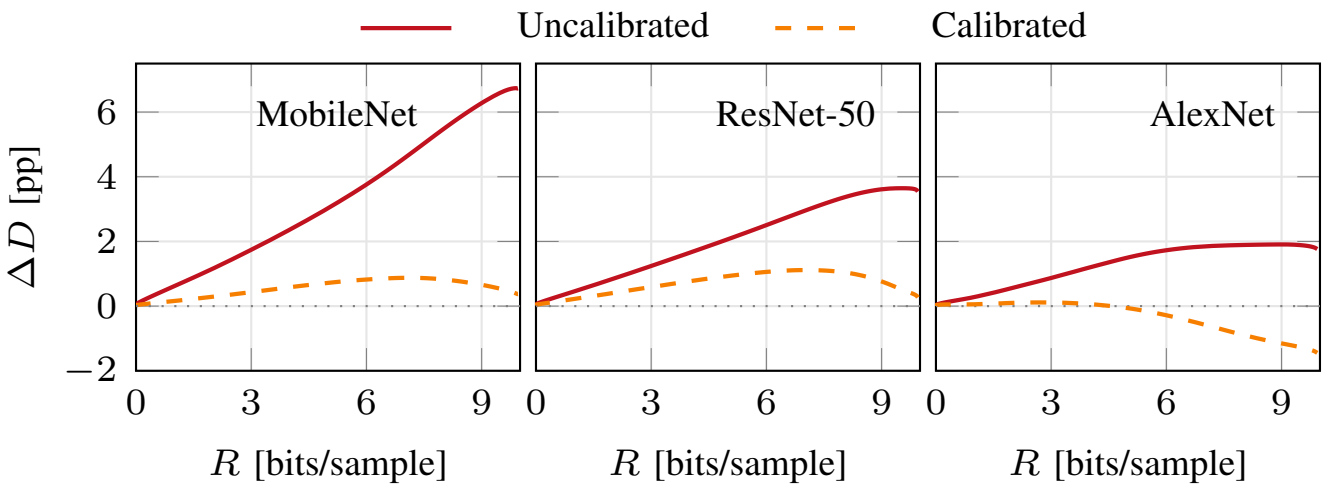
\begin{figure}[t]
\centering
\begin{tikzpicture}

\pgfplotsset{
    delta axis/.style={
        font=\scriptsize,
        width=1in,
        height=0.8in,
        xmin=0,
        xmax=10,
        ymin=-0.02,
        ymax=0.075,
        xtick={0,3,6,9},
        ytick={-0.02,0,0.02,0.04,0.06},
        grid=major,
        grid style={black!10},
        xlabel near ticks,
        ylabel near ticks,
        unbounded coords=discard,
        scale only axis,
        scaled y ticks=false,
        ymin=-2,
        ymax=7.5,
        ytick={-2,0,2,4,6},
        scaled y ticks=false,
        tick label style={font=\scriptsize},
    },
}

\begin{axis}[
    delta axis,
    name=mobilenet axis,
    ylabel={$\Delta D$ [pp]},
	ylabel style={
	    font=\scriptsize,
	    yshift=-3pt,
	},
    xlabel={$R$ [bits/sample]},
    legend to name=deltalegend,
    legend columns=2,
    legend cell align=left,
    legend style={
        draw=none,
        fill=none,
        inner xsep=0,
        inner ysep=0,
        column sep=10pt,
        font=\scriptsize,
    },
]

\addplot[delta raw]
table[
    x=rate,
    y expr=100*(\thisrow{distortion}-\thisrow{surrogate_distortion}),
    col sep=comma
]
{data/mobilenet_large/tmrd.csv};
\addlegendentry{Uncalibrated}

\addplot[delta cal]
table[
    x=rate,
    y expr=100*(\thisrow{distortion}-\thisrow{surrogate_distortion}),
    col sep=comma
]
{data/mobilenet_large/tmrd_calibrated.csv};
\addlegendentry{Calibrated}

\addplot[black!50, dotted, thin]
    coordinates {(0,0) (10,0)};
\panelmark[0.75,0.9]{MobileNet}
\end{axis}

\begin{axis}[
    delta axis,
    name=resnet axis,
    at={(mobilenet axis.north east)},
    anchor=north west,
    xshift=3pt,
    xlabel={$R$ [bits/sample]},
    yticklabels={},
]

\addplot[black!50, dotted, thin]
    coordinates {(0,0) (10,0)};

\addplot[delta raw]
table[
    x=rate,
    y expr=100*(\thisrow{distortion}-\thisrow{surrogate_distortion}),
    col sep=comma
]
{data/resnet50/tmrd.csv};

\addplot[delta cal]
table[
    x=rate,
    y expr=100*(\thisrow{distortion}-\thisrow{surrogate_distortion}),
    col sep=comma
]
{data/resnet50/tmrd_calibrated.csv};
\panelmark{ResNet-50}
\end{axis}

\begin{axis}[
    delta axis,
    name=alexnet axis,
    at={(resnet axis.north east)},
    anchor=north west,
    xshift=3pt,
    xlabel={$R$ [bits/sample]},
    yticklabels={},
]

\addplot[black!50, dotted, thin]
    coordinates {(0,0) (10,0)};

\addplot[delta raw]
table[
    x=rate,
    y expr=100*(\thisrow{distortion}-\thisrow{surrogate_distortion}),
    col sep=comma
]
{data/alexnet/tmrd.csv};

\addplot[delta cal]
table[
    x=rate,
    y expr=100*(\thisrow{distortion}-\thisrow{surrogate_distortion}),
    col sep=comma
]
{data/alexnet/tmrd_calibrated.csv};
\panelmark{AlexNet}
\end{axis}

\node[anchor=south]
    at ([yshift=-2pt]resnet axis.north)
    {\pgfplotslegendfromname{deltalegend}};

\end{tikzpicture}
\caption{$\Delta D$ for selected ImageNet
classifiers, w/ and w/out calibration.}
\label{fig:tmrd_distortion_mismatch}
\end{figure}

Lemma~\ref{lemma: match point} shows that all matching channels share the normalizing denominator $\mathcal Z_\star(W)$. This common structure allows us to cancel the denominator and determine which posterior quantities must be available from $U$.

\begin{lemma}[Information required from $U$]
\label{lemma: point specific info}
Let $\mathcal A_U=\{k:r_U(k)>0\}$ denote the active reconstruction
labels. For every $k,\ell\in\mathcal A_U$, a matching channel satisfies
\begin{equation}
    \lambda \cdot \bigl(\eta_k(W)-\eta_\ell(W)\bigr)
    =
    \log_2
    \frac{q_U(k\mid U)r_U(\ell)}
         {q_U(\ell\mid U)r_U(k)} .
    \label{eq:active-posterior-contrasts}
\end{equation}
Thus, if $m$ labels are active, $U$ must determine the $m-1$ posterior
differences relative to any one active label. If both channels have full
support, then $p(Y\mid U)=p(Y\mid V)=p(Y\mid W)$ almost surely.
\end{lemma}

\begin{proof}
Taking the ratio of \eqref{eq:point-equivalence} for labels $k$ and
$\ell$ cancels the common denominator $Z_\star(W)$. Taking logarithms
gives \eqref{eq:active-posterior-contrasts}. Its right-hand side is
determined by $U$, so the corresponding posterior differences must also
be determined by $U$.

Under full support, the $K-1$ differences relative to one label, together
with $\sum_k\eta_k(W)=1$, determine the complete posterior.
Consequently, $p(Y\mid W)$ can be recovered from $U$, which gives
$p(Y\mid U)=p(Y\mid W)$. Applying the same argument to the reference
channel gives $p(Y\mid V)=p(Y\mid W)$.
\end{proof}

Lemma~\ref{lemma: point specific info} identifies two regimes. In the
\textit{sparse-support regime}, the point-specific information requirement
involves only the posterior differences among the active labels, once the
reconstruction marginal is fixed. This provides a possible route to a
simpler representation. In the \textit{full-support regime}, matching even one
operating point requires preserving the complete task posterior.
Complexity reduction is then more challenging, as no task-posterior information can be discarded.

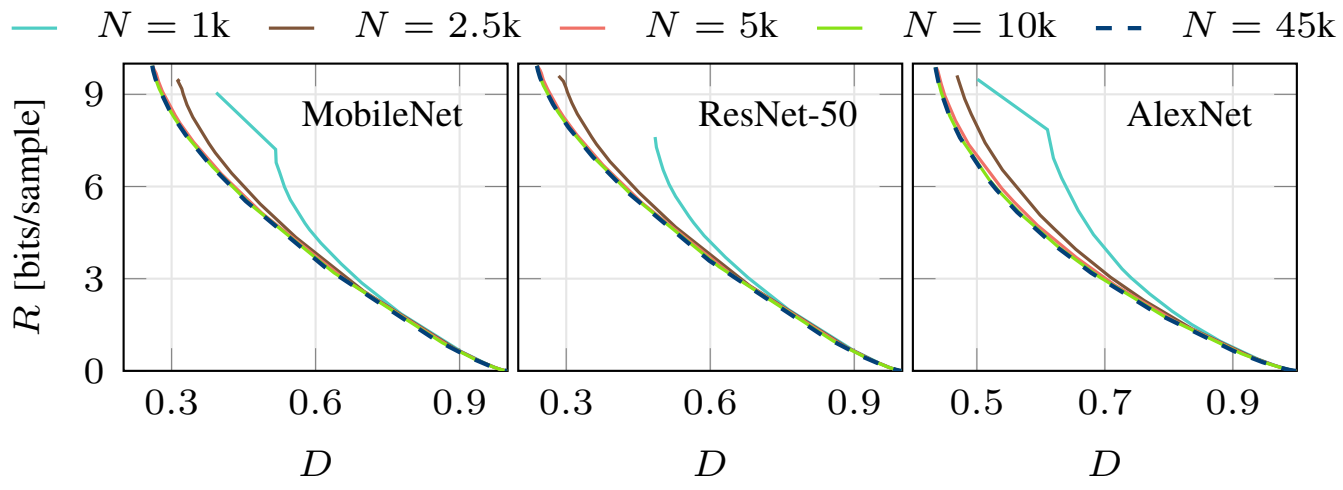
\begin{figure}[t]
\centering
\begin{tikzpicture}

\def\BAseed{1}

\pgfplotsset{
    every axis/.append style={
        font=\scriptsize,
        width=1in,
        height=0.8in,
        xmin=0.2, xmax=1.0,
        ymin=0, ymax=10,
        xtick={0.3,0.6,0.9},
        ytick={0, 3, 6, 9},
        grid=major,
        grid style={black!10},
        xlabel near ticks,
        ylabel near ticks,
        unbounded coords=discard,
        scale only axis,
    },
}

\newcommand{\BAplot}[2]{%
    \addplot[
        #2,
        restrict expr to domain={
            \thisrow{N_train}
        }{#1:#1},
        restrict expr to domain={
            \thisrow{train_seed}
        }{\BAseed:\BAseed}
    ] table[
        x=eval_label_distortion,
        y=eval_rate,
        col sep=comma
    ] {\BAfile};
}

\begin{axis}[
    name=mobilenet axis,
    ylabel={$R$ [bits/sample]},
    xlabel={$D$},
    legend to name=samplelegend,
    legend columns=5,
    legend style={
        draw=none,
        fill=none,
        font=\scriptsize,
        inner xsep=0pt,
        inner ysep=0,
        column sep=5pt,
        legend image post style={xscale=0.5}
    }
]

\def\BAfile{data/mobilenet_large/tmrd_calibrated_n_ablation.csv}

\BAplot{1000}{ba1k}
\addlegendentry{$N=1$k}

\BAplot{2500}{ba2500}
\addlegendentry{$N=2.5$k}

\BAplot{5000}{ba5k}
\addlegendentry{$N=5$k}

\BAplot{10000}{ba10k}
\addlegendentry{$N=10$k}

\BAplot{45000}{ba45k}
\addlegendentry{$N=45$k}
\panelmark{MobileNet}
\end{axis}

\begin{axis}[
    name=resnet axis,
    at={(mobilenet axis.north east)},
    anchor=north west,
    xshift=2pt,
    xlabel={$D$},
    yticklabels={}
]

\def\BAfile{data/resnet50/tmrd_calibrated_n_ablation.csv}

\BAplot{1000}{ba1k}
\BAplot{2500}{ba2500}
\BAplot{5000}{ba5k}
\BAplot{10000}{ba10k}
\BAplot{45000}{ba45k}
\panelmark{ResNet-50}
\end{axis}

\begin{axis}[
    name=alexnet axis,
    at={(resnet axis.north east)},
    anchor=north west,
    xshift=2pt,
    xlabel={$D$},
    xmin=0.4,
    xtick={0.5,0.7,0.9},
    yticklabels={}
]

\def\BAfile{data/alexnet/tmrd_calibrated_n_ablation.csv}

\BAplot{1000}{ba1k}
\BAplot{2500}{ba2500}
\BAplot{5000}{ba5k}
\BAplot{10000}{ba10k}
\BAplot{45000}{ba45k}
\panelmark{AlexNet}
\end{axis}

%

\node[anchor=south]
    at ([yshift=-2pt, xshift=-6pt]resnet axis.north)
    {\pgfplotslegendfromname{samplelegend}};

\end{tikzpicture}

\caption{Sensitivity of surrogate BA rate--distortion
operating points to fitting sample size for selected
ImageNet classifiers.}
\label{fig:ba_sample_size}
\end{figure}

Since rate--distortion theory does not model computational cost, the information requirements above do not by themselves guarantee reductions in model size or operation count\footnote{Predictive
$\mathcal{V}$-information~\cite{Xu_ICLR2020} models computational
restrictions through a prescribed predictor family, although it does not
model coding rate.}. They nevertheless explain the trends
examined in the next section.

\section{Numerical Illustration and Complexity}
\label{sec:results}

To illustrate the rate--distortion bounds, we consider three standard
classification benchmarks: MNIST, CIFAR-100, and
ImageNet. 
We evaluate the MNIST and CIFAR-100 models on their respective test
sets\footnote{Since the framework is intended purely for benchmarking, bound fitting and evaluation use the same benchmark set.}.
For ImageNet, we evaluate the models on its $50{,}000$-image validation
set\footnote{We use $5{,}000$ randomly selected images for optional
temperature calibration and the remaining $N=45{,}000$ images for
evaluation.}.
For MNIST, we train a simple LeNet-inspired classifier
\cite{Lecun_1996ProcIEEE}, achieving $99.2\%$ accuracy
($D_{\mathrm{HTM}}=8\times10^{-3}$). For CIFAR-100, we use a fine-tuned
VGG-16~\cite{Simonyan_2014arxiv}, achieving $74\%$ accuracy
($D_{\mathrm{HTM}}=0.26$).

For ImageNet, we consider four representative classifiers: MobileNet-V3 Large, ResNet-50, ConvNeXt-Tiny, and AlexNet~\cite{Paszke2019NeurIPS}. 
These models span different accuracy, memory-footprint, latency and computational regimes, as summarized in Table~\ref{tab:models}. We report model size and operation count
separately because memory and arithmetic costs do not induce the
same model ordering. AlexNet clearly illustrates this: despite
requiring only $0.71$ GFLOP per image, it has the largest model
footprint and the lowest classification accuracy among the selected
ImageNet models.

Fig.~\ref{fig:model_aware_bounds} compares the oracle (oRD) and model-aware bounds (iE\&C, E\&C, TMRD and TS) introduced in Section~\ref{sec:classification-computation} across the three benchmarks.
On MNIST, iE\&C, E\&C, and TMRD closely track the oracle, consistent with previous observations that both iRD~\cite{Yu_ICC2025} and practical E\&C schemes~\cite{Bajic2025MIRP} lie close to oRD.
CIFAR-100 and ImageNet exhibit the expected hierarchy between oracle, soft-output (TMRD), and hard-output limits (iE\&C, E\&C and TS).
On ImageNet, the largest gap between TMRD and iE\&C occurs for AlexNet, indicating that the score information discarded by the hard decision can be particularly valuable for less accurate classifiers.

Beyond its role as an upper bound, the time-sharing curve (TS) also admits a direct computational interpretation.
Its activation probability $\alpha$ is the fraction of samples for which the task model is evaluated. If $C_{\mathrm{on}}$ denotes the dynamic cost of one model evaluation, the corresponding average cost is $ C_{\mathrm{TS}}(\alpha)=\alpha C_{\mathrm{on}}$.
Hence, average dynamic costs, such as operation count and inference energy, scale linearly with $\alpha$.
Time sharing, therefore, provides a simple joint rate--distortion--computation trade-off without modifying the task model.

\begin{table}[t]
\centering
\caption{Representative ImageNet classifiers. Size assumes FP16 weights. Latency measurements come from Qualcomm AI Hub on Snapdragon 8 Gen 3 NPU.} 
\label{tab:models}
\setlength{\tabcolsep}{3.5pt}
\begin{tabular}{lrrrr}
\toprule
Model & Acc. [\%] & Size [MB] & GFLOPs & Latency [ms] \\
\midrule
MobileNet-V3-Large & 74.04 & 10.97  & 0.22 & 0.683 \\
ResNet-50         & 76.13 & 51.11  & 4.09 & 1.617\\
ConvNeXt-Tiny     & 82.52 & 57.18  & 4.46 & 2.477 \\
AlexNet           & 56.52 & 122.20 & 0.71 & -- \\
\bottomrule
\end{tabular}
\end{table}

The dashed orange curves in the ImageNet panels show that temperature calibration has little effect on the TMRD curves. 
The finite-sample computation, however, uses the scores as surrogates for $p(Y\mid V)$, so calibration can improve the surrogate distortion without changing the information contained in $V$. 
Fig.~\ref{fig:tmrd_distortion_mismatch} quantifies this effect by plotting the percentage-point gap between the empirical task distortion in \eqref{eq:class-observed-distortion} and the surrogate distortion in \eqref{eq:class-ba-distortion}: $\Delta D=100(\hat D-\hat D^{\mathrm{plug}})$.
Calibration generally moves $\Delta D$ closer to zero, supporting the use of the surrogate in the finite-sample TMRD computation.

Figure~\ref{fig:ba_sample_size} examines the sensitivity of the surrogate BA operating points to the fitting sample size $N$ for selected ImageNet classifiers. For each $N$, the channels are fitted using the empirical score distribution and evaluated on the same $45{,}000$ labeled images, reporting rate and task distortion $D$. The curves for $N=5{,}000$ and $N=10{,}000$ closely follow the $45{,}000$-sample reference. Smaller fitting sets produce larger deviations, particularly for $N=1{,}000$ in the high-rate region, while the differences diminish as the target distortion increases.

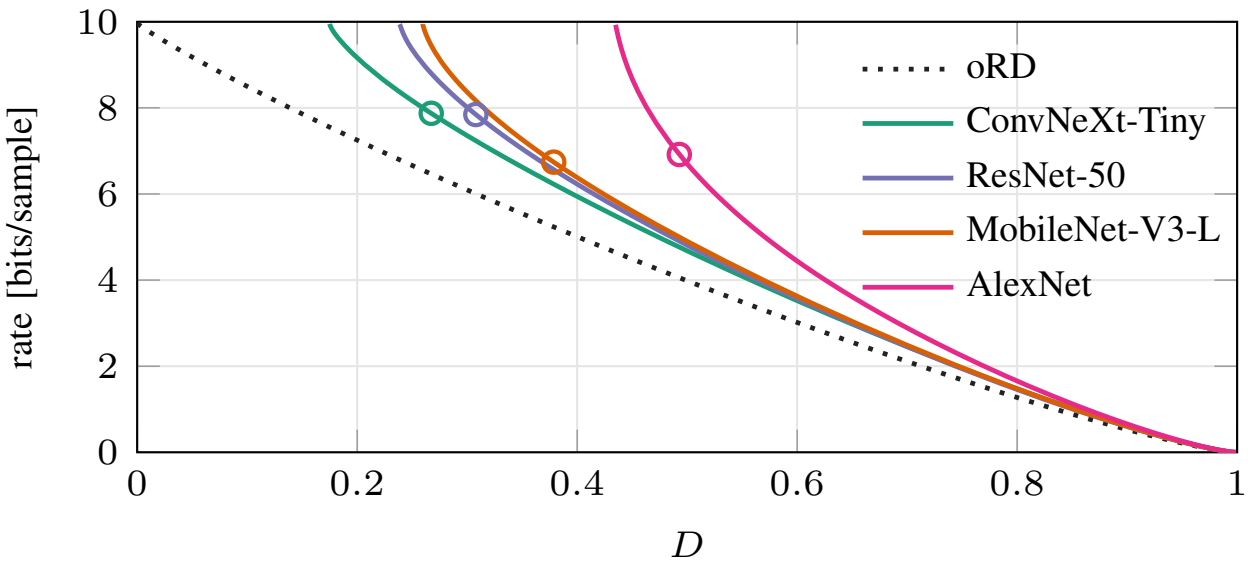
\begin{figure}[t]
\centering
\begin{tikzpicture}

\begin{axis}[
    width=\columnwidth,
    height=0.5\columnwidth,
    xmin=0.0,
    xmax=1.0,
    ymin=0,
    ymax=10,
    xlabel={$D$},
    ylabel={rate [bits/sample]},
    xtick={0,0.2,0.4,0.6,0.8,1.0},
    ytick={0,2,4,6,8,10},
    xlabel near ticks,
    ylabel near ticks,
    grid=major,
    grid style={black!10},
    tick label style={font=\scriptsize},
    label style={font=\scriptsize},
    legend style={
        font=\scriptsize,
        draw=none,
        fill=none,
        at={(1.01,0.98)},
        anchor=north east
    },
    legend cell align=left,
    unbounded coords=discard
]

\addplot[
    no marks,
    draw=color_ord,
    line width=0.9pt,
    dotted
]
table[x=distortion,y=rate,col sep=comma]
{data/ord.csv};
\addlegendentry{oRD}

\addplot[
    no marks,
    draw=color_convnext,
    line width=0.9pt
]
table[x=distortion,y=rate,col sep=comma]
{data/convnext_tiny/tmrd.csv};
\addlegendentry{ConvNeXt-Tiny}

\addplot[
    no marks,
    draw=color_resnet,
    line width=0.9pt
]
table[x=distortion,y=rate,col sep=comma]
{data/resnet50/tmrd.csv};
\addlegendentry{ResNet-50}

\addplot[
    no marks,
    draw=color_mobilenet,
    line width=0.9pt
]
table[x=distortion,y=rate,col sep=comma]
{data/mobilenet_large/tmrd.csv};
\addlegendentry{MobileNet-V3-L}

\addplot[
    no marks,
    draw=color_alexnet,
    line width=0.9pt
]
table[x=distortion,y=rate,col sep=comma]
{data/alexnet/tmrd.csv};
\addlegendentry{AlexNet}

\addplot[
    only marks,
    mark=o,
    mark size=2pt,
    line width=0.8pt,
    color=color_resnet,
    forget plot
]
coordinates {(0.30791,7.84555)};

\addplot[
    only marks,
    mark=o,
    mark size=2pt,
    line width=0.8pt,
    color=color_mobilenet,
    forget plot
]
coordinates {(0.37872,6.73987)};

\addplot[
    only marks,
    mark=o,
    mark size=2pt,
    line width=0.8pt,
    color=color_convnext,
    forget plot
]
coordinates {(0.26735, 7.87409)};

\addplot[
    only marks,
    mark=o,
    mark size=2pt,
    line width=0.8pt,
    color=color_alexnet,
    forget plot
]
coordinates {(0.49289, 6.91734)};

\end{axis}

\end{tikzpicture}
\caption{ImageNet TMRD curves and oRD. Markers indicate
the lowest-rate points with all $1000$ reconstruction
classes above marginal probability $10^{-6}$.}
\label{fig:tmrd_models_ord}
\end{figure}

To compare the task information retained by different models and provide an empirical counterpart to the analysis in Section~\ref{sec:point-specific-information}, Fig.~\ref{fig:tmrd_models_ord} shows their estimated TMRD curves alongside the oRD curve. Higher-accuracy models have smaller $D_{\rm HTM}$ and attain lower task distortions. The markers denote the lowest-rate points at which all reconstruction classes remain numerically active, showing that the full-support regime considered in Lemma~\ref{lemma: point specific info} spans a substantial portion of each curve. The curves remain separated throughout this regime and become markedly closer only at higher distortions, where some reconstruction classes become inactive. \emphasis{This behavior is qualitatively consistent with
the point-specific theoretical analysis: the benefit of greater task-model complexity
depends on the selected rate--distortion operating point.} For example, MobileNet-V3-Large requires only $0.22$ GFLOP/image yet closely matches the TMRD performance of the computationally more expensive ResNet-50 over a substantial portion of the distortion range. AlexNet also shows that neither model size nor operation count alone determines TMRD performance.

\emphasis{More generally, TMRD can guide \textit{model selection}: under a given computational budget, one can select the model that offers the lowest rate at the target distortion, or vice versa.}

\subsection{Benchmarking practical task-oriented codecs}

\begin{figure}[t]
\centering
\begin{tikzpicture}

\begin{axis}[
    width=\columnwidth,
    height=0.45\columnwidth,
    xmode=log,
    xmin=7e-5,
    xmax=0.2,
    ymin=62,
    ymax=76.2,
    xlabel={bpp},
    ylabel={Accuracy [\%]},
    grid=major,
    grid style={color=black!10!white},
    xlabel near ticks,
    ylabel near ticks,
    unbounded coords=discard,
    tick label style={font=\scriptsize},
    label style={font=\scriptsize},
    legend columns=3,
    legend cell align=left,
    legend style={
        font=\scriptsize,
        draw=none,
        fill=none,
        at={(0.45, 0.98)},
        anchor=south,
        row sep=-1pt,
        column sep=5pt
    },
]

\addplot[
    no marks,
    draw=color_ord,
    line width=1pt,
    dotted
]
table[
    col sep=comma,
    x expr=\thisrow{rate}/(224*224),
    y expr=100*(1-\thisrow{distortion})
]{data/ord.csv};
\addlegendentry{oRD}

\addplot[
    no marks,
    draw=color_resnet,
    line width=0.8pt
]
table[
    col sep=comma,
    x expr=\thisrow{rate}/(224*224),
    y expr=100*(1-\thisrow{distortion})
]{data/resnet50/tmrd.csv};
\addlegendentry{TMRD}

\addplot[
    no marks,
    draw=color_resnet_quantized,
    line width=0.8pt,
	dashed
]
table[
    col sep=comma,
    x expr=\thisrow{rate}/(224*224),
    y expr=100*(1-\thisrow{distortion})
]{data/resnet50_quantized/tmrd.csv};
\addlegendentry{TMRD Q}

\addplot[
    no marks,
    draw=color_iec2,
    line width=0.8pt
]
table[
    col sep=comma,
    x expr=\thisrow{rate}/(224*224),
    y expr=100*(1-\thisrow{distortion})
]{data/resnet50/iec.csv};
\addlegendentry{iE\&C}

\addplot[
    mark=square*,
    mark size=1pt,
    line width=0.7pt,
    draw=color_sota1
]
table[
    x=bpp,
    y=acc
]{data/model_splitting/sota1_imagenet.csv};
\addlegendentry{Split 1}

\addplot[
    mark=square*,
    mark size=1pt,
    line width=0.7pt,
    draw=color_sota2
]
table[
    x=bpp,
    y=acc
]{data/model_splitting/sota2_imagenet.csv};
\addlegendentry{Split 2}

\addplot[
    mark=triangle*,
    mark size=1.2pt,
    line width=0.7pt,
    draw=color_atc0
]
table[
    col sep=comma,
    x expr=\thisrow{rate_total_model}/(224*224),
    y expr=100*\thisrow{accuracy}
]{data/adaptive_transform_coding/atc_resnet50_k=1.csv};
\addlegendentry{ATC ($M=1$)}

\addplot[
    mark=triangle*,
    mark size=1.2pt,
    line width=0.7pt,
    draw=color_atc1
]
table[
    col sep=comma,
    x expr=\thisrow{rate_total_model}/(224*224),
    y expr=100*\thisrow{accuracy}
]{data/adaptive_transform_coding/atc_resnet50_k=5.csv};
\addlegendentry{ATC ($M=5$)}

\addplot[
    mark=triangle*,
    mark size=1.2pt,
    line width=0.7pt,
    draw=color_atc2
]
table[
    col sep=comma,
    x expr=\thisrow{rate_total_model}/(224*224),
    y expr=100*\thisrow{accuracy}
]{data/adaptive_transform_coding/atc_resnet50_k=20.csv};
\addlegendentry{ATC ($M=20$)}

\end{axis}

\end{tikzpicture}
\caption{Rate--accuracy comparison of two ResNet-50 splits and ATC with oRD, iE\&C and estimated TMRD for the original and
quantized models.}
\label{fig:split_tmrd}
\end{figure}
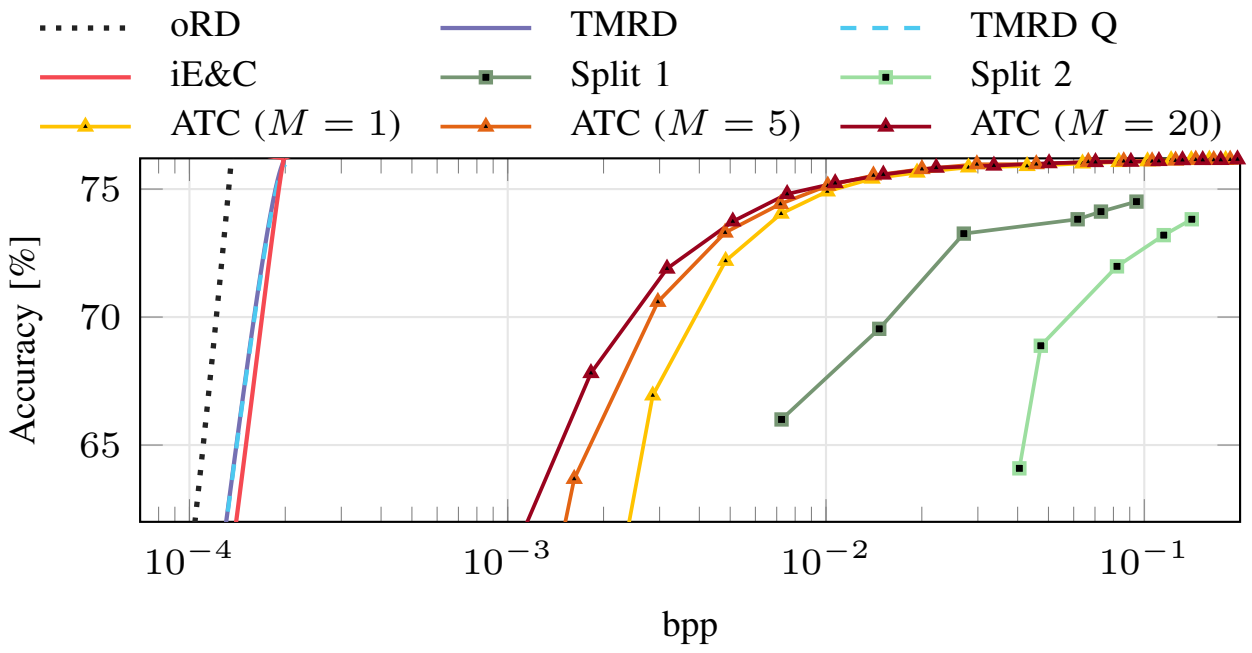

Figure~\ref{fig:split_tmrd} compares the proposed bounds with practical
ResNet-50 coding systems in terms of classification accuracy and
rate in bits per pixel (bpp)\footnote{Rate in bpp is obtained by
dividing the average number of bits per image by the image input resolution ($224\times224$ for ImageNet).}. We consider two settings: model splitting,
using the configurations in \cite{Harell2025TPAMI}, and multi-task
feature coding, using adaptive transform coding
(ATC)~\cite{Enttsel_SPL2026}. 
Beyond the overhead associated with one-shot coding of practical TOSC schemes, these comparisons expose two additional sources of rate overhead relative to the asymptotic single-task benchmark: limited encoder complexity and the preservation of information for multiple tasks.

Model splitting reduces transmitter computation by running only part of the task model at the transmitter, compressing its intermediate features, and completing inference at the receiver. In \cite{Harell2025TPAMI}, Split~1 runs ResNet-50 through Block~0 of Layer~4 at the transmitter and the remaining layers run at the receiver\footnote{Layer names follow \cite{Harell2025TPAMI}; see Fig.~18 of its supplementary material for an architectural illustration.}. Its task-model front end occupies $29.17$~MB. Split~2 splits earlier, after Block~4 of Layer~3, reducing this footprint to $14.85$~MB.

Both configurations employ a single depthwise-separable convolutional layer to produce a compressed latent representation, which is quantized and entropy-coded using a Gaussian scale hyperprior. A corresponding decoder reconstructs the features before the remaining classifier layers are applied. The task-model weights are kept frozen during codec training. 

Figure~\ref{fig:split_tmrd} shows that both split systems
operate well above TMRD, with Split~2 requiring a higher
rate than Split~1 at the same accuracy. Moving the split
deeper therefore trades additional transmitter computation
for a lower rate.

To interpret this gap, let $S_1$ and $S_2$ denote the corresponding split features and consider the ideal feature-coding
limits. Since $S_1$ is a deterministic function of $S_2$,
and $V$ of $S_1$,
\begin{equation}
R_X(D)\leq R_{S_2}(D)\leq R_{S_1}(D)\leq R_V(D).
\label{eq:split-tmrd-ordering}
\end{equation}
Thus, the gap cannot be attributed to insufficient task information at the split point: an unrestricted encoder could compute $V$ from either feature and implement its optimal test channel. 

\emphasis{Section~\ref{sec:point-specific-information} suggests
preserving only the optimal channel at the chosen
operating point. Yet, in the full-support regime of
Lemma~\ref{lemma: point specific info}, this channel
determines the full posterior, or the score vector
in the plug-in computation\footnote{For ResNet-50, with marginal threshold $10^{-6}$,
all $1000$ classes remain active down to $69.5\%$
accuracy, and $987$ remain active at $62.2\%$.}. Exact preservation thus
requires a lightweight encoder to reproduce this
information more efficiently than the remaining
classifier layers. 
Since those layers are already designed and trained for efficient inference, this is a demanding requirement.
At larger distortions, cheaper
approximations may nevertheless approach the benchmark.}

For multi-task feature coding, ATC compresses embeddings from the average-pooling layer before the classification head. It uses mode-dependent linear transforms and quantizers modeled by a Gaussian mixture model (GMM) with $M$ modes. As shown in Fig.~\ref{fig:split_tmrd}, increasing $M$ improves rate--accuracy performance at the cost of greater computation and memory: for $M=5$, the codec alone occupies $41.94$~MB. 
Even at $M=20$, a substantial gap to TMRD still remains, highlighting the distinction between ATC's objective of preserving features for multiple downstream tasks and TMRD's classification-specific objective.
Indeed, if the downstream task were known, an ideal encoder could evaluate the classification head to obtain $V$ and implement the corresponding TMRD-optimal test channel.

Finally, weight quantization, commonly applied at deployment,
offers another way to reduce the task-model footprint~\cite{Gholami_2022}. The 8-bit weight-quantized ResNet-50 available in PyTorch~\cite{Paszke2019NeurIPS} occupies $25.6$~MB, comparable to the Split~1 task-model front end. Yet, its TMRD Q curve, shown in dashed cyan in Fig.~\ref{fig:split_tmrd}, nearly overlaps that of the original ResNet-50. 
Thus, for this model, quantization approximately halves the weight footprint while leaving the estimated TMRD essentially unchanged.

\section{Conclusion}

We developed model-aware rate--distortion limits for single-task
TOSC and Blahut--Arimoto procedures for estimating them from hard and soft classifier outputs.
We characterized the task information required to match a selected operating point and demonstrated its practical relevance to model selection. 
Practical codec comparisons with TMRD illustrate rate overheads associated with encoder complexity constraints and broader task requirements, while weight quantization reduces model footprint with negligible changes to estimated TMRD.

\bibliographystyle{IEEEtran}
\bibliography{refs_abrv.bib}

\end{document}